\documentclass[onecolumn,a4paper,10pt,aps,superscriptaddress,raggedbottom]{revtex4-2}
\usepackage[T1]{fontenc}
\usepackage{amsmath,graphicx}
\usepackage[hidelinks]{hyperref}
\hypersetup{
    pdftitle={Collective coordination through delayed mechanical feedback in ant collectives},
    pdfauthor={Atanu Chatterjee, Itai Madar, Nir Gov, Ofer Feinerman}
}

\begin{document}
\title{Collective coordination through delayed mechanical feedback in ant collectives}

\author{Atanu Chatterjee}
\email{atanu.chatterjee@colorado.edu}
\affiliation{BioFrontiers Institute, University of Colorado Boulder, USA}

\author{Itai Madar}
\affiliation{BioFrontiers Institute, University of Colorado Boulder, USA}

\author{Nir Gov}
\affiliation{Department of Chemical and Biological Physics, Weizmann Institute of Science, Israel}

\author{Ofer Feinerman}
\email{ofer.feinerman@weizmann.ac.il}
\affiliation{Department of Physics of Complex Systems, Weizmann Institute of Science, Israel}

\begin{abstract}
Groups of individuals can coordinate their actions by sensing forces transmitted through a shared cargo. A rigid load couples individuals through the motion of the object as a whole, and the mechanical feedback is near-instantaneous. However, a flexible load deforms locally, changing the mechanical feedback across the group and allowing different regions to respond at different times. Despite such constraints, how a living collective can still sustain coordination through these spatially delayed responses remains an open question. Here, we study groups of \textit{Paratrechina longicornis} ants as they cooperatively transport a flexible cargo. By varying cargo size, bending stiffness, and boundary conditions, we resolve how mechanics and geometry shape collective responses. Field experiments reveal spatially ordered reversals, with different regions temporarily moving in opposite directions. Supported by simulations and mean-field theory, we explain this sequence through local pulling responses coupled to cargo deformation and predict delays across conditions.
\end{abstract}

\maketitle

\section*{Introduction}
How does a group coordinate when feedback is delayed, and its own actions continually reshape the medium through which its members interact? Collective navigation, sensing, and decision-making emerge from local interactions through which individuals sense and respond to cues from others in the group~\cite{Couzin2005Leadership,Berdahl2013EmergentSensing}. The spatial organization of these interactions~\cite{Ballerini2008Topological} and the timing of individual responses~\cite{Attanasi2014Information,Rosenthal2015HiddenNetworks,Amichay2024Temporal} shape collective dynamics, which can unfold on timescales distinct from those of individuals~\cite{Cavagna2017DynamicScaling,Cavagna2023NaturalSwarms}. When individuals interact through a deformable material, their actions also change the medium coupling them. Local forces can bend one region before distant regions respond, altering the direction and timing of mechanical feedback across the group. 

Work on embodied intelligence has shown how physical interactions between a body and its environment can help organize behavior~\cite{Pfeifer2007Embodiment}. At the collective scale, animals form mechanically adaptive structures and materials, including honeybee swarms, ant bridges and rafts, and entangled worm aggregates~\cite{Peleg2018BeeAdaptation,Reid2015LivingBridges,Mlot2011Rafts,Tennenbaum2016AntRheology,OzkanAydin2021WormBlobs}. Elastic coupling also supports coordinated human movement, with stiffness influencing the information exchanged through touch~\cite{Ganesh2014PhysicalInteraction,Takagi2018HardSoft,Takagi2019CollectiveGoal}. Mechanically linked robots and active elastic structures similarly convert local actuation into coherent motion, buckling-driven translation, and adaptive locomotion~\cite{Pratissoli2023MechanicalCoupling,Xi2024Buckling,Veenstra2025AdaptiveSolids}. These findings show how mechanics can organize collective action. However, how such coordination persists when mechanical feedback is delayed and continually altered by the group's own actions remains poorly understood.

\begin{figure}
    \centering
    \includegraphics[width=0.9\linewidth]{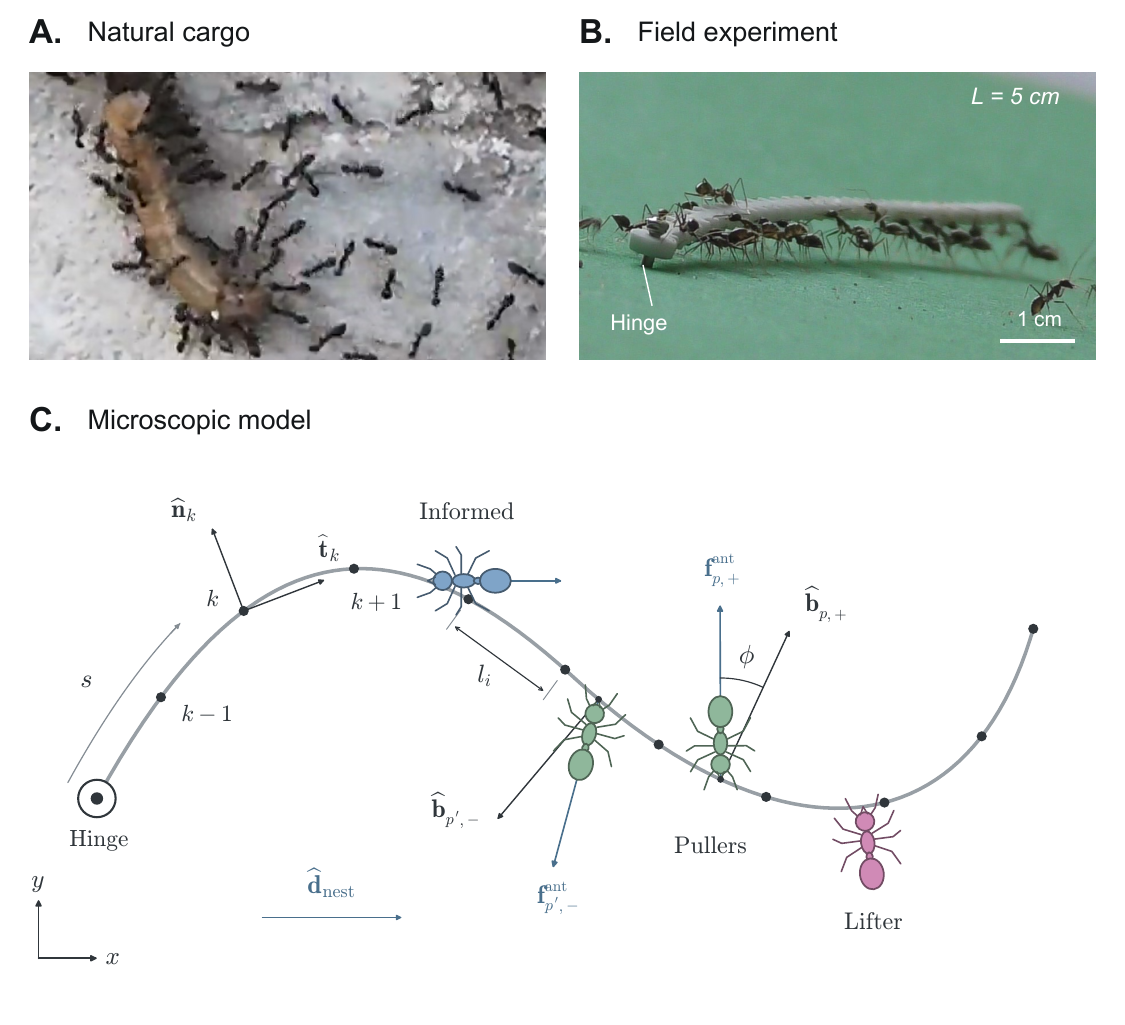}
    \caption{\textbf{Cooperative transport of a deformable cargo.} (A) Longhorn crazy ants (\textit{P. longicornis}), cooperatively transporting a dead worm in the field. (B) A snapshot of the field experiment. Ants interact with a flexible rod hinged at one end, allowing the rod to rotate and bend while preventing rigid-body translation. (C) Elastica model of the deformable load and ant--rod interactions. The gray centerline represents the elastic rod, with dark nodes marking its discretization and a hinge fixing one end. The local tangent and normal are $\hat{t}_k$ and $\hat{n}_k$, while $l_i$ denotes segment length, and $s$ is arc length measured from the hinge. Blue, green and red ants represent informed ants, uninformed pullers and lifters, respectively. Informed ants pull towards the nest direction, $\hat{d}_{\mathrm{nest}}$, whereas uninformed pullers respond to local mechanical forces; lifters exert no in-plane active force. Pullers at distinct sites $p$ and $p^\prime$ illustrate the two rod sides, with active forces $f^\mathrm{ant}$ and outward normals $\hat{b}$ labeled by site and side. The angle $\phi$ measures the pulling direction relative to the local outward normal. Ant forces deform the rod, whose mechanical response guides subsequent pulling.}
    \label{fig:ants}
\end{figure}

Cooperative transport by ants provides a natural, tractable setting for studying this feedback. Ants sense and respond to local forces when collectively transporting a shared cargo, providing a direct physical link between individual decision-making and emergent collective action~\cite{Gelblum2015AntAmplification,Feinerman2018Physics,Chatterjee2025MechanicalLeader}. This mechanical coupling supports geometric problem solving and obstacle negotiation, including collective oscillations when direct progress is blocked~\cite{Dreyer2025Puzzle,Gelblum2016Oscillations,Gelblum2020DisorderedNavigation,Ron2018Bistability}. All these previous studies explored the collective transport of rigid objects. Natural cargo, however, often includes compliant structures, such as plant material and elongated, flexible prey (Fig.~\ref{fig:ants}A). In these objects, a local pull can bend a nearby region before distant regions complete their response, changing both the shape being transported and the mechanical feedback available to other ants. The cargo therefore becomes part of the coordination process, with its changing shape altering the interactions between the ants which form the basis for their coordination during the collective transport.

Here, we combine field experiments on cooperative transport by \textit{Paratrechina longicornis} with a microscopic ant-rod elastica model and mean-field theory to study collective decision-making through delayed mechanical feedback (Fig.~\ref{fig:ants}B,C). We attach slender, rod-shaped cargos at one end to separate rotation and bending from overall translation, and allow ants to pull them towards the nest (Fig.~\ref{fig:ants}B). Their centerline provides a single spatial coordinate along which to measure the progression of collective motion, while the rods deform in the plane. We vary rod length, thereby changing both group size and cargo mechanics, at two bending rigidities under hinged and clamped boundary conditions. Short hinged rods undergo nearly rigid-body rotation, whereas longer hinged rods and clamped rods exhibit bounded bending oscillations. In longer rods, reversals progress from the fixed end to the free tip, revealing coordination that is spatially limited along the rod length, with different regions temporarily moving in opposite directions. Using mean-field theory, we explain weak-bending rotations and link the reversal sequence to local responses coupled through deformation, predicting approximate delays across lengths and constraints.

Finally, we ask how this coordination supports free transport and obstacle negotiation in nature. During free transport, bent configurations become more persistent as transport speed increases, while simulations reveal that larger groups can lose transport directionality when acting on compliant loads. At an obstacle, a bent rod can remain trapped while continued pulling sustains oscillations around the contact point, whereas a shorter rod can slide free. To our knowledge, this study provides the first account of organismal coordination through a shared load that the group continually reshapes. By resolving how local responses spread through the deforming cargo and predicting their timing, we connect individual pulling to the emergence of collective motion and its effectiveness in cooperative transport.

\section*{Results}
\subsection*{Deformation shapes collective dynamics}
\begin{figure}
    \centering
    \includegraphics[width=1\linewidth]{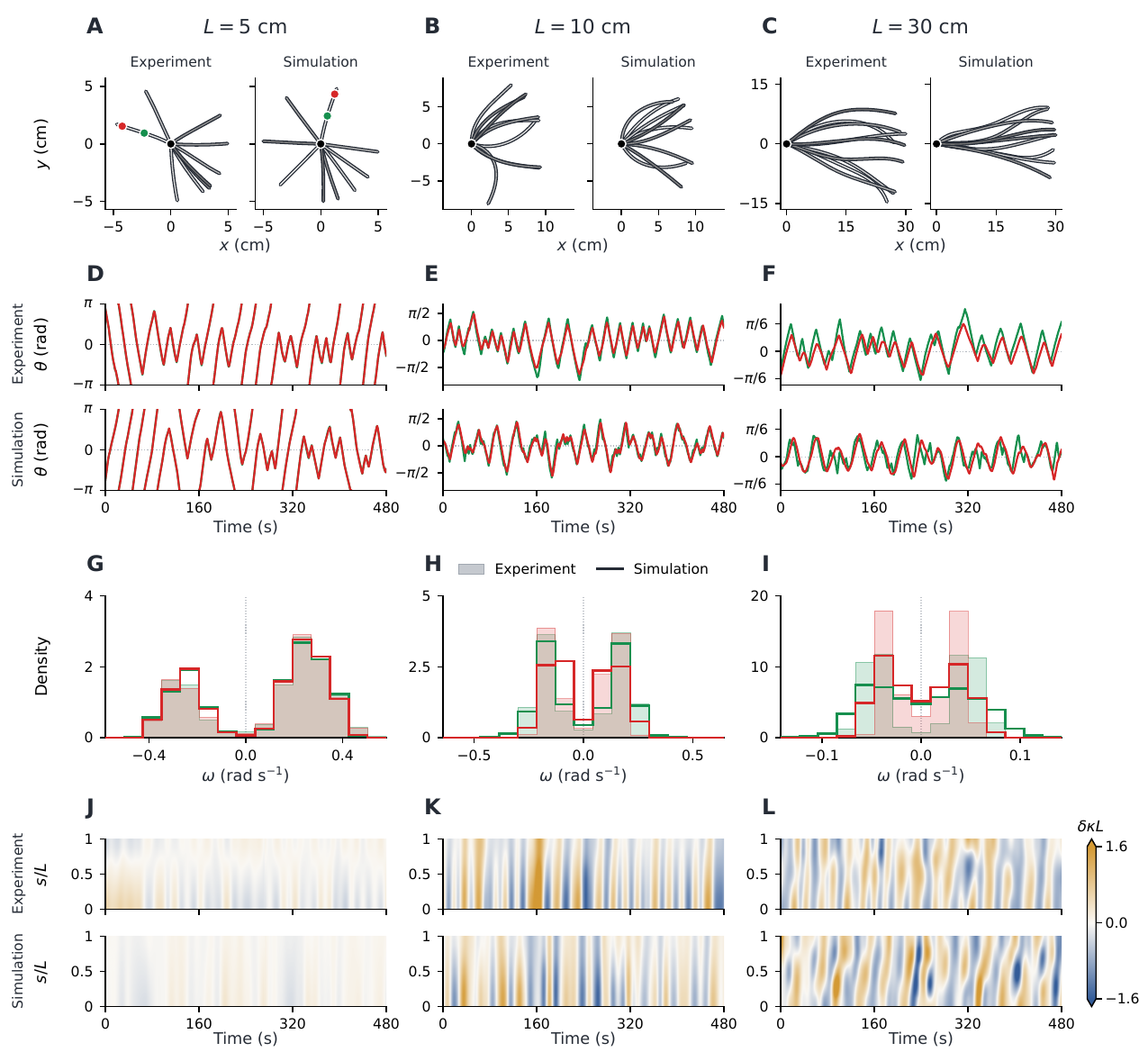}
    \caption{\textbf{Length-dependent collective dynamics in experiment and simulation.} Hinged rods with bending rigidity $EI=6.5\,\mathrm{mN\,cm^2}$ and lengths of 5, 10 and 30 cm (left, middle and right columns). Each condition shows one experimental recording and one microscopic simulation over retained 480 s windows; simulation initialization of 500 s is excluded. (A--C) Nine representative configurations, with experiment on the left and simulation on the right. Black circles mark the hinge, and configurations progress from light to dark in time. (D--F) Chord angles, $\theta$, measured from the hinge to positions $s/L = 0.5$ (green) and 0.9 (red), marked by the corresponding colored dots in A, with experiment shown above simulation. Here, $L$ is contour length and $s$ is arc length measured from the hinge. Each record uses its mean near-tip direction as a rightward reference axis and proxy for the nest direction. Rotating angles are wrapped at $\pm\pi$, with traces interrupted at wrap crossings. (G--I) Probability densities of the corresponding signed angular velocities, $\omega=\dot{\theta}$, shown as filled distributions for experiment and solid outlines for simulation. (J--L) Spatiotemporal maps of dimensionless curvature fluctuations, $\delta\kappa L$, relative to the time-averaged curvature at each position, with experiments shown above simulations. Blue and amber denote negative and positive deviations on a common scale from $-1.6$ to 1.6. Experimental group estimates and microscopic model parameters are given in Supplementary Tables S1 and S4, respectively.}
    \label{fig:expsim}
\end{figure}

We fixed one end of a rod and allowed the ants to pull it towards the nest. Their collective pulling drove sustained motion through rotation and bending. We used rods of four lengths, $L=5$, 10, 20 and 30 cm, at two bending rigidities, $EI=5$ and $6.5\,\mathrm{mN\,cm^2}$, where $E$ is Young's modulus and $I$ is the second moment of area of the rod's cross-section, under hinged and clamped conditions. The hinge permitted rotation about the attachment point, whereas the clamp restricted it. Increasing rod length changed both the mechanical response of the cargo and the space available for carriers. With approximately five attachment sites per centimeter on each side, the four lengths supported nominal maximum group sizes of $N_{\mathrm{max}}=50$, 100, 200 and 300 ants. Actual occupancy varied, with rough mean group sizes of approximately 45, 95, 155 and 140 ants for $L=5$, 10, 20, 30 cm respectively in the hinged $EI=6.5\,\mathrm{mN\,cm^2}$ experimental trials (Supplementary Table S1).

The recordings revealed a change from nearly rigid rotation in short hinged rods to sustained bending oscillations in longer rods (Fig.~\ref{fig:expsim}A--F). To understand how local pulling generates these motions, we developed a theoretical model in which we coupled an elastic rod with a microscopic model of how ants attach and pull (or lift) during cooperative transport. The rod was described using a discrete elastica formulation~\cite{Bergou2008DiscreteRods}, with motion governed by stretching and bending forces, ant pulling forces, and drag. Informed carriers pulled towards the nest (for a transient period); uninformed pullers responded to locally sensed mechanical forces and tended to pull in the direction the rod was already moving, while lifters exerted no in-plane active force~\cite{Gelblum2015AntAmplification,Feinerman2018Physics}. Stochastic attachment, detachment and changes in carrying state, together with finite adjustment of pulling directions, coupled carrier behavior to cargo deformation. Force scales and conversion, forgetting and reorientation rates were shared across conditions, while attachment, detachment, drag and orientation-response parameters were calibrated for each condition (Methods and Supplementary Table S4). 

For the 5 cm rod, experiment and simulation showed repeated full rotations while the cargo largely preserved its shape (Fig.~\ref{fig:expsim}A,D,J). Angular velocities measured midway along the rod and near its distal end were almost identical, consistent with the rod moving approximately as one body. Completed rotations took approximately 23 s in both descriptions, and the signed angular-velocity distributions reflected persistent rotation in either direction between reversals (Fig.~\ref{fig:expsim}G). These persistent rotations are expected for a rigid-rod-like object carried by $N\sim50$ ants, which is much larger than the critical number ($\sim5$) needed for ants to exhibit emergent cooperativity~\cite{Gelblum2015AntAmplification,Gelblum2016Oscillations,Chatterjee2025MechanicalLeader}. 

A mean-field description with fixed populations ($N\sim N_\mathrm{max}$) admits a closed-form approximation in this weak-bending regime. It predicts the small deformation maintained during rotation, arising because approximately uniform collective pulling is opposed by drag that increases with distance from the hinge. The predicted bending profile varies with the rod's orientation, while the finite-segment approximation gives a rotation period of approximately 22 s (Methods; Supplementary Fig.~S12). Thus, nearly rigid rotation can coexist with a small, dynamically maintained deformation.

Longer rods instead bent as they swept back and forth (Fig.~\ref{fig:expsim}B,C,E,F). In the displayed recordings at $EI=6.5\,\mathrm{mN\,cm^2}$, angular sweeps became narrower between 10 and 30 cm, while the mean time to complete a cycle increased from approximately 26 to 38 s (Supplementary Table S1). Microscopic simulations reproduced these bounded sweeps and the main features of their angular-velocity distributions (Fig.~\ref{fig:expsim}H,I). In both experiment and simulation, different positions along the rod moved at different angular velocities, so the cargo changed shape during each sweep. We quantified these changes through dimensionless curvature fluctuations,
\begin{equation}
    \delta\kappa(s,t)L
    =
    \left[\kappa(s,t)-\langle\kappa(s,t)\rangle_t\right]L
    \label{eq:curvature_fluctuations}
\end{equation}
where $\kappa(s,t)$ is the finite-scale curvature estimated from the centerline, and the time average is taken separately at fixed arc-length coordinate $s$ along the rod. These maps show how bending changes along the rod during each collective sweep (Fig.~\ref{fig:expsim}K,L). This combination of bounded motion and deformation was also reproduced by the nonlinear mean-field description using one shared effective parameter set across lengths, although the angular excursions and cycle durations agreed less closely with the experiments (Supplementary Figs.~S10 and S11).

\begin{figure}[p]
    \centering
    \includegraphics[width=0.68\linewidth]{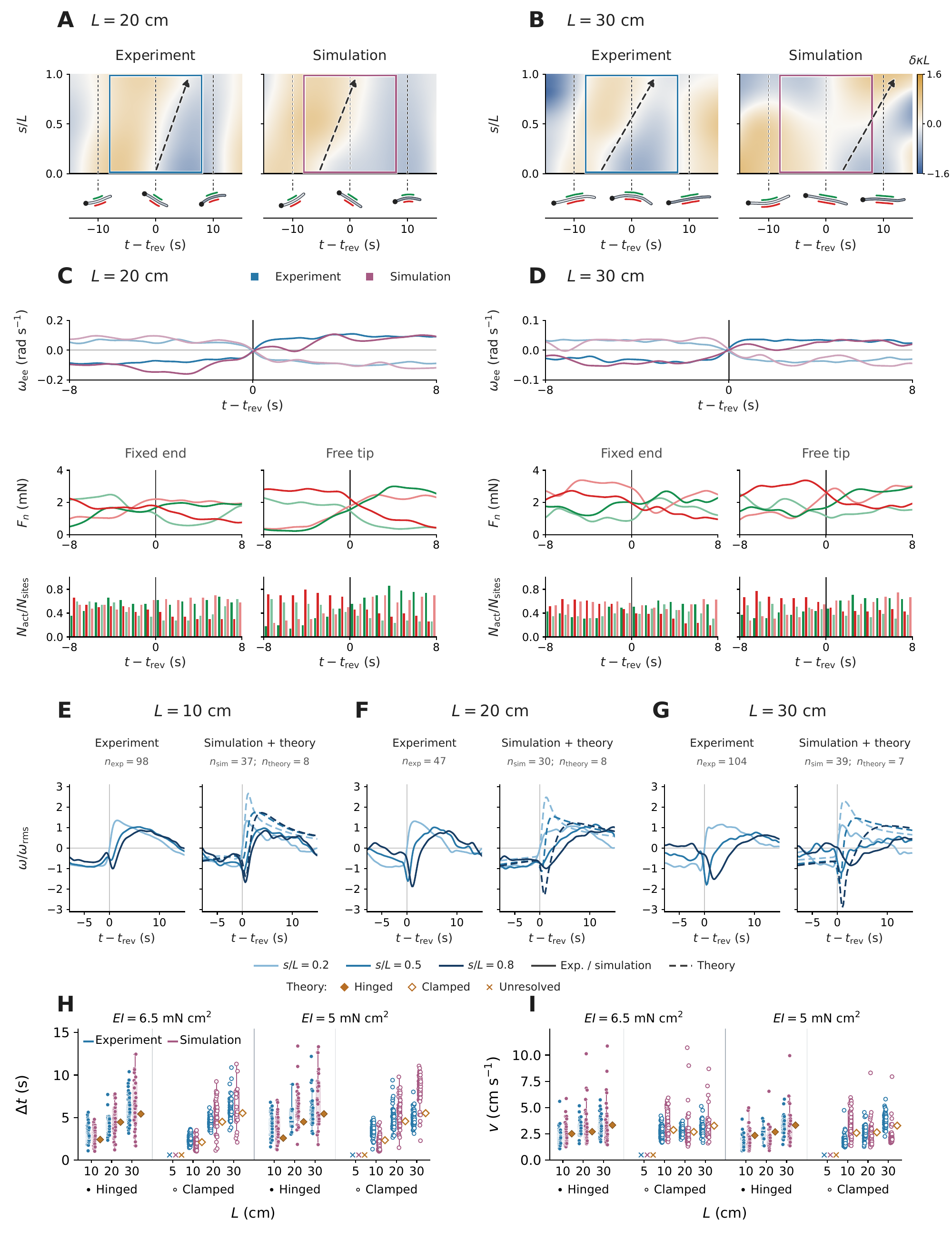}
    \caption{\textbf{Collective reorganization propagates along a deformable load.} (A,B) Curvature fluctuations, $\delta\kappa L$, around selected reversals of hinged rods with $EI=6.5\,\mathrm{mN\,cm^2}$ and $L=20$ cm (A) and 30 cm (B), in experiment and simulation. Each map spans 30 s around an independently selected end-to-end reversal, $t_{\mathrm{rev}}$. Arc length $s$ runs from the hinge ($s/L=0$) to the free end ($s/L=1$). Dashed vertical lines at $t-t_{\mathrm{rev}}=-10$, 0, and 10 s identify the configurations below; black circles mark the hinge, and red and green distinguish the lateral sides of the rod. Blue and amber denote negative and positive curvature deviations from the temporal mean. Dashed arrows provide visual guides to progression from the fixed end towards the free tip in experiment and simulation. Outlined intervals correspond to the negative-to-positive reversal examples in C,D. (C,D) Top: end-to-end angular velocity, $\omega_{\mathrm{ee}}$, in experiment (blue) and simulation (purple). Middle and bottom: simulated normal forces, $F_n$, and active-site fractions, $N_{\mathrm{act}}/N_{\mathrm{sites}}$, for the same simulation events, separated by lateral side and by the halves nearer the fixed end and free tip. Throughout C,D, darker and lighter colors indicate negative-to-positive and positive-to-negative reversals, respectively, each aligned to its own reversal time. Green and red identify the same physical lateral sides in both events. Forces are resolved along each side's outward local normal. Active sites contain informed and uninformed pulling ants; fractions use the available sites in the corresponding half and side. Vertical lines mark the end-to-end reversal. (E--G) Reversal-aligned tangent angular velocities for hinged rods with $EI=6.5\,\mathrm{mN\,cm^2}$ and $L=10$, 20 and 30 cm, respectively. Each pair shows experiment on the left and microscopic simulation (solid) with four-mode theory (dashed) on the right, at $s/L=0.2$, 0.5 and 0.8. Colors identify position $s/L$ along the rod. Events are aligned using the reversal near the fixed end ($s/L=0.2$), oriented towards positive post-reversal motion and normalized by the root mean square angular velocity at each position before averaging. All three descriptions use the same observation and processing. Experimental counts $n=98$, 47 and 104, simulation counts $n=37$, 30 and 39, and theory counts $n=8$, 8 and 7 refer to repeated reversals within one recording or trajectory per length. (H,I) Delay $\Delta t$ (H) and speed $v$ (I) of retained fronts propagating from $s/L=0.2$ to 0.8, towards the free tip, across both rigidities and boundary conditions. Blue and purple denote experiment and microscopic simulation; amber diamonds show event medians from one four-mode trajectory per condition. Filled and open symbols denote hinged and clamped rods. Boxes show medians and interquartile ranges, whiskers reach the most extreme points within 1.5 interquartile ranges, and points show retained events. Hinged 5 cm rods are excluded; crosses for clamped 5 cm rods indicate unresolved fronts under the common criteria.}
    \label{fig:waves}
\end{figure}

The transition from rigid-body rotations to bounded oscillations was also observed in earlier experiments with disc-shaped rigid cargo when a stiff rod connecting the cargo to a fixed point was replaced by a flexible string~\cite{Gelblum2016Oscillations}. While the cargo remained rigid, its connection changed from a stiff rod with no bending or stretching to a string with zero bending resistance. Moreover, the ants only pulled the cargo attached to the tip of the rod or string. Here, the cargo is the rod itself, on which ants pull uniformly along its length. Since the cargo has finite flexibility, we can go through the rotations-to-oscillations transition by varying a continuous parameter $L$, which changes both the effective group size, $N$, and the effective bending stiffness. 

A simple force balance illustrates why length strongly affects the rod's response. For ants distributed uniformly at linear density $\rho$, let $q_\parallel=\eta\rho f_0$ denote the compressive force per unit length, where $f_0$ is the single-ant force and $\eta$ accounts for the fraction and directional coherence of forces contributing to compression. An accumulated compressive load of order $q_\parallel L$ competes with the elastic force scale $EI/L^2$, giving a characteristic length
\begin{equation}
    \ell_b \sim
    \left(\frac{EI}{\eta\rho f_0}\right)^{1/3}
    \label{eq:cr_buckling}
\end{equation}
At full site occupancy, $\rho=10\,\mathrm{cm^{-1}}$, and with $f_0=0.1\,\mathrm{mN}$, this gives characteristic scales of $1.7\,\eta^{-1/3}$ and $1.9\,\eta^{-1/3}$ cm for $EI=5$ and $6.5\,\mathrm{mN\,cm^2}$, respectively. Thus, the 30\% increase in bending rigidity changes this length scale by only approximately 10\%, whereas loading relative to bending resistance grows as $L^3$ at fixed density and force organization. Length, therefore, provides not only a control for group size, but a strong mechanical control without changing the material or cross-section.

The distinction between short-rod rotation and longer-rod oscillation persisted at both bending rigidities across all lengths (Supplementary Fig.~S3 and Table~S1). However, restricting rotation at the mount changed the short-rod behavior. Under clamped conditions, all four lengths exhibited bounded oscillations at both rigidities, in experiment and microscopic simulation (Supplementary Fig.~S4 and Table~S2). These comparisons show how cargo deformation and mounting constraints organize collective motion. Coordination persists as bending develops, but it is expressed through spatially varying motion whose progression along the rod we examine next.

\begin{figure}[p]
    \centering
    \includegraphics[width=0.64\linewidth]{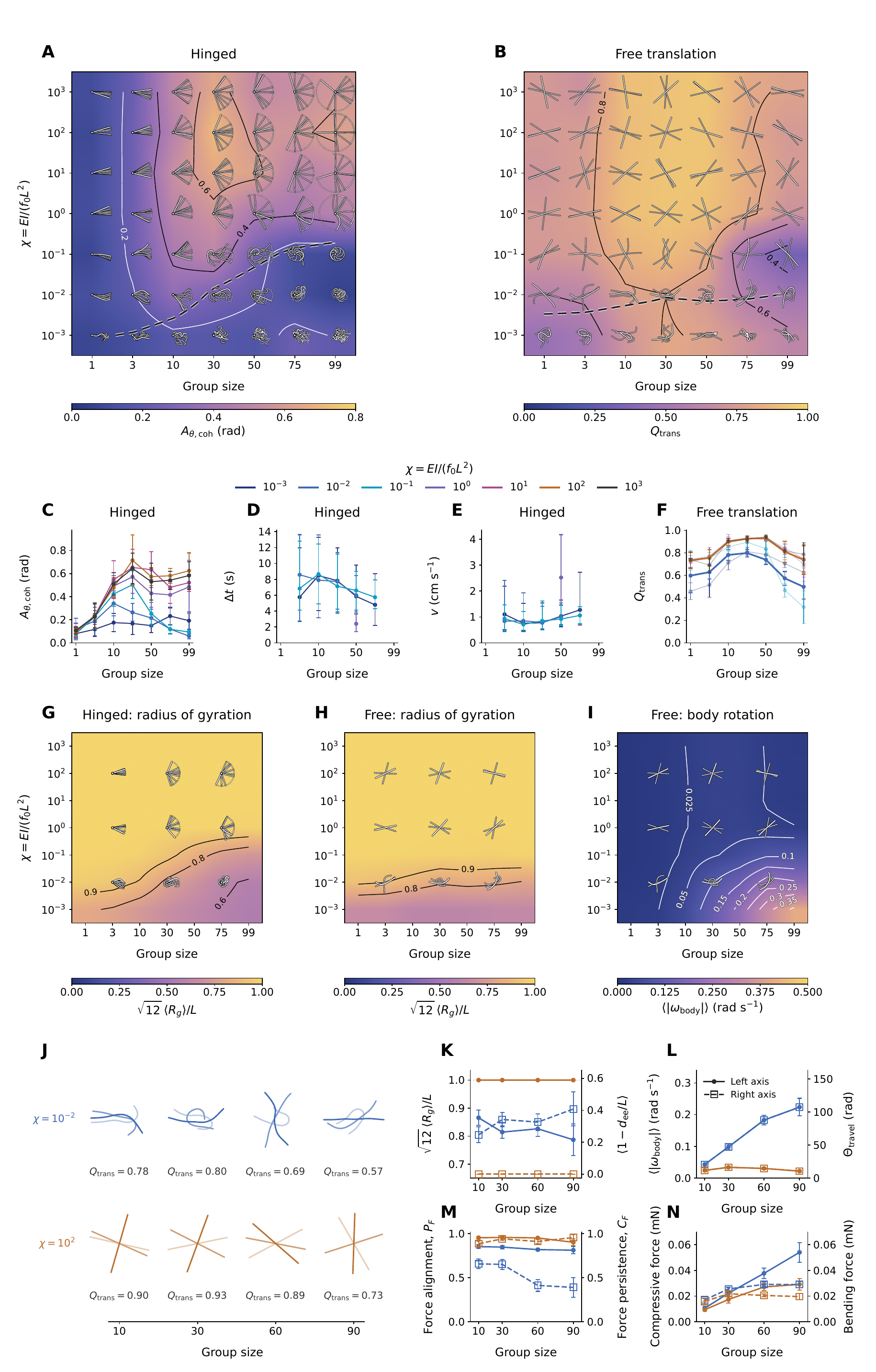}
    \caption{\textbf{Group size and cargo elasticity jointly shape collective motion.} Simulations at fixed rod length $L=10\,\mathrm{cm}$, with ten independent realizations per condition. (A,B) Atlases of the coherence-weighted angular index for hinged rods (A) and transport directionality for free rods (B). Backgrounds show interpolated ensemble means, with metric contours and representative configurations. Dashed lines indicate the bending-to-crumpling crossover. (C) Coherence-weighted angular index, $A_{\theta,\mathrm{coh}}$. (D,E) Reversal delay, $\Delta t$ (D), and propagation speed, $v$ (E), from $s/L=0.2$ to 0.8, using the criteria in Fig.~\ref{fig:waves}. Points show means of realization-level event medians; whiskers span the 10th--90th event percentiles with equal weight per realization. (F) Transport directionality, $Q_{\mathrm{trans}}$ for the two rigidities selected for J--N are emphasized. (G,H) Normalized radius of gyration for hinged (G) and free (H) rods. (I) Mean absolute body angular velocity of free rods. (J) Representative free-rod configurations at $N=10$, 30, 60 and 90 for $\chi=10^{-2}$ (blue) and $10^2$ (orange). Three configurations from one realization per condition, at 820, 1180 and 1540 s, are centered on their COM, retaining their laboratory-frame orientations and a common spatial scale. Shading progresses from light to dark with advancing in time with their ensemble-mean $Q_{\mathrm{trans}}$ shown at the base for each case. (K) Normalized radius of gyration (left axis) and mean end-to-end shortening (right axis). The gray reference marks a straight, unstretched rod. (L) Mean absolute body angular velocity (left) and accumulated angular travel including turning in both directions (right). (M) Active-force alignment, $P_F$ (left), and force-direction persistence, $C_F$, evaluated at a lag of 10 s (right). (N) Mean force magnitudes arising from compressed axial segments (left) and bending (right), averaged identically over all vertices and time, with matching axis scales for group size. Colors in K--N match J; filled circles and solid lines use left axes, and open squares and dashed lines use right axes. Points and error bars in C,F,K--N show means and sample standard deviations across ten independent realizations. Within each rigidity, attachment rates set the target population while the remaining model parameters were held fixed.}
    \label{fig:regimes}
\end{figure}

\subsection*{Collective reversals unfold through delayed local responses}
In the longer rods, reversals involved a progression of bending along the rod length, in both hinged and clamped boundary conditions. Representative events in the 20 and 30 cm hinged rods showed curvature changes developing near the mounted end and progressing towards the free tip, in both experiments and microscopic simulations (Fig.~\ref{fig:waves}A,B). The microscopic model allowed us to examine the local forces and carrying states underlying this motion. Changes in normal forces and the fractions of active ants followed different time courses in the halves nearer the fixed end and free tip (Fig.~\ref{fig:waves}C,D). The simulated reversals therefore involved a spatial reorganization of pulling as the cargo changed shape.

To examine which parts of this feedback were sufficient to produce the reversal sequence, we complemented the microscopic model with a deterministic mean-field description. The microscopic model includes stochastic attachment, detachment and changes in carrying state. The mean-field description holds the informed and uninformed populations fixed, while retaining changes in the local pulling imbalance between the two sides of each segment and its coupling to rod motion. This imbalance responds over a finite time to the component of each segment's motion perpendicular to its local tangent, while the resulting pulling forces act against elasticity and drag to determine subsequent deformation. A segment can therefore begin to reverse while its pulling state still retains a bias associated with the preceding motion. The mean-field model tests whether these local responses, coupled through the changing rod shape, can produce the observed progression without changes in recruitment (Methods; Supplementary Figs.~S10 and S11 and Table~S5). To obtain a simpler description of the rod's changing shape, we approximated its tangent-angle profile using four spatial modes with time-dependent amplitudes. These modes describe overall orientation and bending along the rod, retaining finite rotations and providing the theory predictions compared below.

We compared the reversal sequence across experiment, microscopic simulation and theory by aligning events to reversals near the fixed end and following local tangent angular velocities at $s/L=0.2$, 0.5 and 0.8. All three descriptions showed sequential reversals along the rod (Fig.~\ref{fig:waves}E--G). Between the crossings near the fixed end and free tip, local angular velocities had opposite signs: one region had already reversed while another continued moving in the preceding direction. In the averaged experimental responses, the crossing intervals increased from approximately 2.2 s at 10 cm to 3.2 s at 20 cm and 6.1 s at 30 cm. The microscopic simulations reproduced this spatial ordering. The reduced theory also captured the sequence, although its responses were sharper and the corresponding intervals were shorter, at approximately 1.5, 2.8 and 4.0 s.

To quantify propagation within individual events, we fitted local tangent-angular-velocity reversal times against position. This gave a delay $\Delta t$ between $s/L=0.2$ and 0.8 and a corresponding reversal-front speed $v=0.6L/\Delta t$ (Methods). For retained fronts in hinged rods at $EI=6.5\,\mathrm{mN\,cm^2}$, median delays for the 10, 20 and 30 cm rods were approximately 2.7, 4.0 and 5.9 s experimentally, compared with 2.8, 4.8 and 6.4 s in microscopic simulations and 2.4, 4.5 and 5.4 s in the theory (Fig.~\ref{fig:waves}H). The corresponding front speeds are compared in Fig.~\ref{fig:waves}I. These event-level delays describe individual ordered reversals and are distinct from the crossing intervals of the averaged responses.

Ordered reversals also occurred at the second bending rigidity and under clamped conditions in experiments and both models (Fig.~\ref{fig:waves}H,I). With its population, response and drag parameters unchanged across conditions, and without fitting directly to the delays or reversal-aligned responses, the theory predicted median delays within 15\% of experiment in ten of the twelve longer-rod conditions. The largest discrepancies occurred for the 10 cm rods at the lower rigidity, while agreement in angular excursions and cycle durations was less complete (Supplementary Figs.~S10--S14). Hinged 5 cm rods were excluded from the front analysis, and fronts in clamped 5 cm rods remained unresolved under the common front selection criteria. Together, the spatial force and state changes resolved by the microscopic model and the persistence of ordered reversals in the mean-field theory support a mechanism in which local carrying responses and cargo deformation jointly organize collective motion.

\subsection*{Group size and elasticity jointly shape collective coordination}
Increasing rod length in the experiments changed both cargo mechanics and the space available for ants. These effects are coupled through mechanical feedback. As collective pulling deforms the cargo, the resulting deformation alters the local forces sensed by the ants, which in turn guide their decision-making and subsequent pulling. To separate the effects of group size and cargo rigidity, we therefore simulated rods of fixed length. We chose an intermediate length of $L=10\,\mathrm{cm}$ and independently varied the target mean attached population, $N$, and the dimensionless rigidity, $\chi=EI/(f_0L^2)$. 

The atlas spans populations from 1 to 100 and rigidities from $10^{-3}$ to $10^3$, with ten independent realizations per condition. We simulated hinged and freely moving rods to compare angular motion with transport (Fig.~\ref{fig:regimes}). The force balance in Eqn.~\eqref{eq:cr_buckling} links these controls through the ratio $\eta N/\chi$ between compressive loading and bending resistance. If a similar fraction of the ants' force contributes to compression, more ants or a softer rod increase this ratio and favor stronger deformation. In Fig.~\ref{fig:regimes}A,B, the dashed lines mark a bending-to-crumpling crossover, defined by the ensemble-mean normalized radius of gyration reaching 0.8. Representative trajectories and the corresponding clamped atlas are shown in Supplementary Figs.~S5--S7. 

For hinged rods, adding ants initially strengthened angular motion, but its effect depended on cargo rigidity (Fig.~\ref{fig:regimes}A,C). Relatively stiff rods remained extended and supported broad, recurrent sweeps, whereas more deformable rods crumpled and coiled into compact configurations. We quantified recurrent sweeping using
\begin{equation}
    A_{\theta,\mathrm{coh}}
    =
    A_\theta C_\theta R_{\mathrm{cyc}}
    \left\langle
        \left(\frac{d_{\mathrm{ee}}}{L}\right)^2
    \right\rangle_t
    \label{eq:atlas_angular_index}
\end{equation}
where $A_\theta$ is the 5th--95th-percentile semi-amplitude of the detrended, wrapped end-to-end angle, $C_\theta$ measures spectral concentration, and $R_{\mathrm{cyc}}=\min(n_{\mathrm{cyc}}/2,1)$ weights the recurrence of detected cycles. The extension factor, $\langle(d_{\mathrm{ee}}/L)^2\rangle_t$, where $d_{\mathrm{ee}}$ is the end-to-end distance, reduces the contribution of compact configurations. A large value of $A_{\theta,\mathrm{coh}}$ indicates broad, repeated sweeps of an extended rod, whereas the index decreases when sweeping becomes weaker or less regular, or when the rod folds into a compact shape.

For compliant rods, this index peaked at intermediate populations and declined at larger populations, where folding and coiling produced more compact configurations. Finite reversal delays from the fixed end towards the free tip also occurred across several populations and rigidities (Fig.~\ref{fig:regimes}D,E), extending the spatially ordered responses observed experimentally to a wider range of conditions. Group size also influenced the transport of freely moving rods. We quantified how directed the cargo movement was using a transport directionality metric, $Q_{\mathrm{trans}}$, defined as
\begin{equation}
    Q_{\mathrm{trans}}
    =
    \frac{
        \left|\mathbf r_{\mathrm{COM}}(T)
        -\mathbf r_{\mathrm{COM}}(0)\right|
    }{
        \displaystyle\int_0^T
        \left|\dot{\mathbf r}_{\mathrm{COM}}(t)\right|
        \,\mathrm{d}t
    }
    \label{eq:atlas_directionality}
\end{equation}
where $T$ is the observation duration and $\mathbf r_{\mathrm{COM}}(t)=N_v^{-1}\sum_{j=0}^{N_v-1}\mathbf r_j(t)$ is the cargo's center-of-mass position. Here, $\mathbf r_j(t)$ is the position of node $j$, and $N_v$ is the number of equally weighted nodes representing the rod. Values of $Q_{\mathrm{trans}}$ near one indicate nearly straight paths, whereas lower values indicate more circuitous or reversing motion. Intermediate groups generally produced the most directed transport, with larger populations reducing directionality most strongly on compliant loads (Fig.~\ref{fig:regimes}B,F). To understand why transport became less directed at large group sizes, we examined cargo compactness and body rotation across the atlas (Fig.~\ref{fig:regimes}G--I). 

These measurements distinguish changes in shape from reorientation of the cargo as a whole. We compared two representative cases of a soft and a stiff rod at $\chi=10^{-2}$ and $10^2$, respectively, at group sizes of 10, 30, 60, and 90 to connect these changes in motion to the organization of collective pulling (Fig.~\ref{fig:regimes}J--N). Cargo compactness was measured using the radius of gyration, $R_g^2(t)=\left\langle\left|\mathbf r-\mathbf r_{\mathrm{COM}}\right|^2\right\rangle_m$, where $\langle\cdot\rangle_m$ denotes an average over the rod's mass, alongside the mean end-to-end shortening, $\langle1-d_{\mathrm{ee}}/L\rangle_t$. Soft rods were substantially bent and became more compact overall as population increased, whereas stiff rods remained nearly straight (Fig.~\ref{fig:regimes}G,H,K). The two also differed in their reorientation behavior. Whole-body rotation was measured from the best-fit rotation between successive center-of-mass-centered configurations. Its mean absolute rate increased strongly with population for soft rods but remained much smaller for stiff rods (Fig.~\ref{fig:regimes}I,L). We also plot the accumulated angular travel, $\Theta_{\mathrm{travel}}=\int_0^T|\omega_{\mathrm{body}}(t)|\,\mathrm{d}t$, that includes turning in both clockwise and counter-clockwise directions.

We next distinguished how well simultaneous pulls aligned from how persistently their resultant pointed in the same direction. These quantities were measured by
\begin{equation}
    P_F
    =
    \frac{
        \left\langle
            \left|\sum_a\mathbf f_a(t)\right|
        \right\rangle_t
    }{
        \left\langle
            \sum_a|\mathbf f_a(t)|
        \right\rangle_t
    }
    \qquad\text{and}\qquad
    C_F(\tau)
    =
    \left\langle
        \widehat{\mathbf F}_{\mathrm{net}}(t)
        \cdot
        \widehat{\mathbf F}_{\mathrm{net}}(t+\tau)
    \right\rangle_t 
\label{eq:atlas_force_organization}
\end{equation}
where $\mathbf f_a$ is the active force exerted by ant $a$, $\mathbf F_{\mathrm{net}}=\sum_a\mathbf f_a$, and the hat denotes a unit vector. Here, $P_F$ measures the alignment of simultaneous pulls, whereas $C_F(\tau)$ measures how well the resultant pulling direction is maintained over a time lag $\tau$. Values of $C_F$ near one indicate a persistent direction, while values near zero indicate little directional correlation. For soft rods, increasing population from 30 to 90 reduced mean transport directionality from approximately 0.8 to 0.5. Although simultaneous force alignment, $P_F$, remained around 0.8, force-direction persistence, $C_F(\tau)$, at $\tau=10$ s declined from approximately 0.6 to 0.3 (Fig.~\ref{fig:regimes}M). Thus, the ants could pull in substantially aligned directions at a given time while the direction of their combined force became less persistent, accompanying the loss of directed transport.

The force comparison further connected these changes to cargo deformation. We measured the mean local force magnitudes arising from compressed axial segments and from bending, $\overline F_\alpha=\left\langle\frac{1}{N_v}\sum_i\left|\mathbf F_i^\alpha(t)\right|\right\rangle_t$ where $\alpha$ labels the contributions from compressed axial segments and bending, respectively. Forces from compressed segments increased with population, particularly for soft rods, while their bending-force magnitude rose and then leveled off (Fig.~\ref{fig:regimes}N). In the model, deformation changes the local directions along which ants pull, and the resulting forces drive subsequent deformation. The accompanying changes in shape, turning and force organization are consistent with this feedback. Spatial force maps also show that tension and compression coexist along bent rods, so a mean axial force alone does not describe their loading (Supplementary Figs.~S8 and S9).

\begin{figure}
    \centering
    \includegraphics[width=1\linewidth]{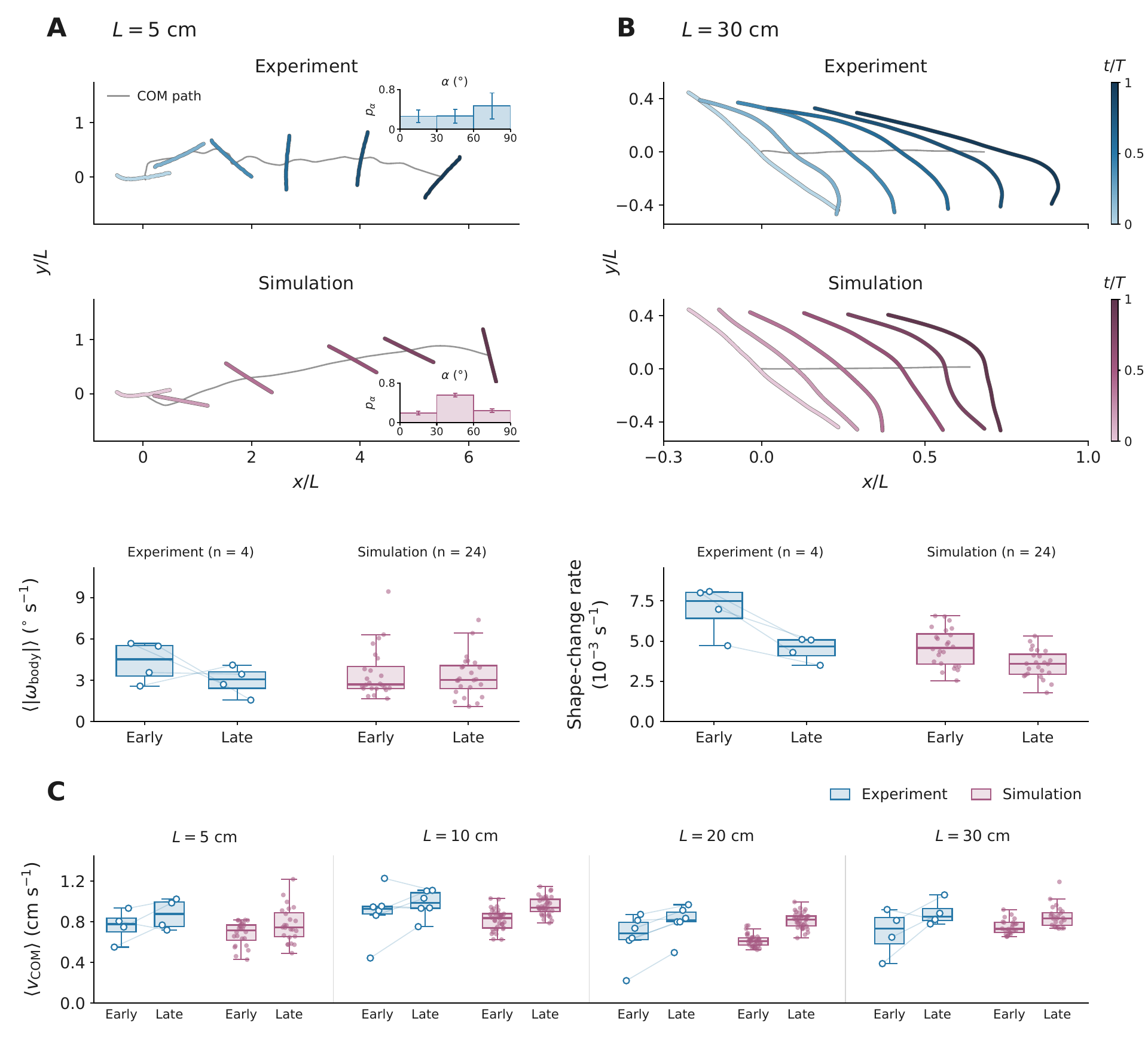}
    \caption{\textbf{Free transport accompanies changes in cargo motion and shape.} Freely moving rods with nominal bending rigidity $EI=6.5\,\mathrm{mN\,cm^2}$. (A,B) Experimental (blue) and simulated (purple) snapshots of 5 cm (A) and 30 cm (B) rods at six equally spaced times between $t/T=0-1$, where $T$ is the recorded trial duration, with time progressing from light to dark as gray curves trace the center of mass. Here, the axes coordinates are normalized by rod length. Insets in A show $p_\alpha$, the fraction of time in each $30^\circ$ bin of the angle $\alpha$ between the rod's long principal axis and its local direction of motion with respect to the nest situated at $\theta=0^\circ$ ($0^\circ$: parallel; $90^\circ$: perpendicular). Bars and error bars show the mean and SD across four experimental and twelve simulation trajectories. Lower panels compare mean absolute body angular velocity (A) and shape-change rate (B) between the first ($t/T=0-0.5$) and second ($t/T=0.5-1$) halves of each trial. Shape-change rate is the spatial RMS difference between length-normalized configurations 2.4 s apart, after removing translation and rotation, divided by 2.4 s. (C) Mean center-of-mass path speed over the same halves. Experimental sample sizes are $n=4$, 6, 6, and 4 for $L=5$, 10, 20, and 30 cm, respectively, while simulations comprise six stochastic realizations per starting experimental condition, with $n=24$, 36, 36, and 24 for $L=5$, 10, 20, and 30 cm, respectively. Boxes show medians and interquartile ranges, whiskers extend to the most extreme observations within 1.5 interquartile ranges, and points show individual placements or realizations. Thin lines connect paired experimental measurements.}
    \label{fig:free}
\end{figure}

Stiff rods provided a contrasting case. They remained extended and showed little body rotation, yet their mean directionality also declined between populations of 30 and 90, from approximately 0.9 to 0.7. Their resultant pulling direction remained persistent over the shorter lag, illustrating that short-time persistence does not guarantee a straight path over the full observation interval. Additional ants therefore increase the available forcing without necessarily improving transport as the outcome depends on both cargo deformation and the spatial and temporal organization of the collective pulling.

\subsection*{Deformation shapes collective transport and obstacle escape}
\begin{figure}
    \centering
    \includegraphics[width=1\linewidth]{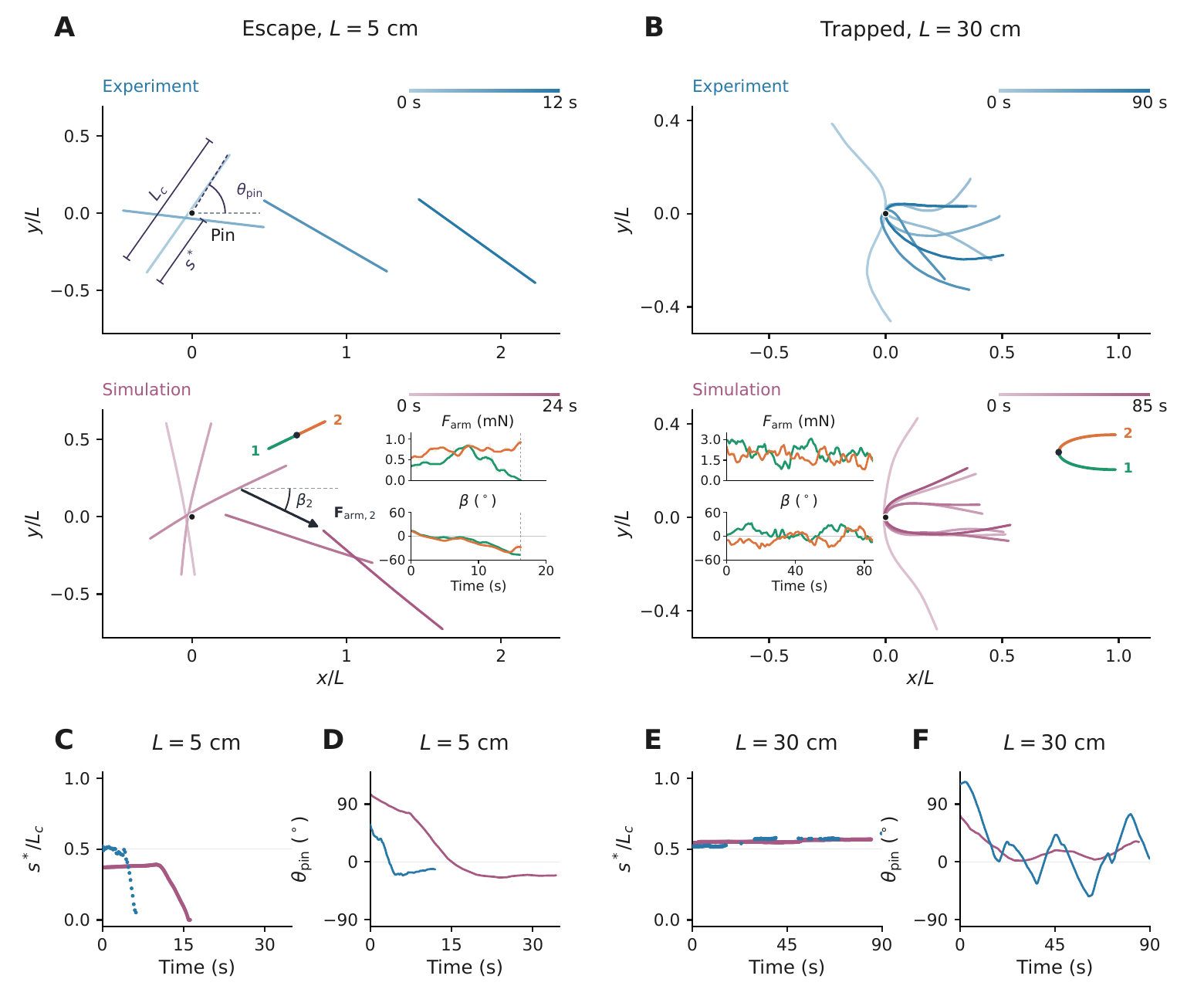}
    \caption{\textbf{Escape and trapping at a localized obstacle.} Selected encounters of 5 and 30 cm rods with bending rigidity $EI=6.5\,\mathrm{mN\,cm^2}$. (A,B) Experimental (blue) and simulated (purple) configurations showing escape of the 5 cm rod (A) and trapping of the 30 cm rod (B) around a fixed pin (black circle). Time progresses from light to dark after the first saved near-contact sample; time bars give the separate recording durations, and coordinates are normalized by rod length. Annotations in A define the instantaneous contour length, $L_c$, the arclength from the first material endpoint to the point nearest the pin, $s^\star$, and the pin-to-opposite-endpoint bearing, $\theta_{\mathrm{pin}}$. Simulation insets show the magnitude, $F_{\mathrm{arm}}$, and direction, $\beta$, of the resultant active ant force on each arm, obtained by summing forces from both lateral sides. The nearest-pin point separates arm 1 (green) from arm 2 (orange), as indicated by the schematics. Angles $\beta$ are measured counterclockwise from the nest direction, along the horizontal axis. The black arrow in A illustrates the arm-2 resultant direction, with illustrative length and placement. The dashed line at 16 s marks the end for the short rod. (C,E) Arclength fraction $s^\star/L_c$ nearest the pin for the 5 and 30 cm rods, respectively. (D,F) Bearing $\theta_{\mathrm{pin}}$ from the pin to a fixed material endpoint, relative to a fixed reference heading; translation contributes after escape. Each length shows one experimental encounter and one selected simulation.}
    \label{fig:escape}
\end{figure}

Having established how transport depends on group size and cargo rigidity in simulations, we next tracked how cargo shape and collective motion evolved during free transport in the field. We used all four lengths at a bending rigidity of $EI=6.5\,\mathrm{mN\,cm^2}$ and compared the first and second equal-duration halves of each recorded placement. The 5 cm rods translated while rotating, with the mean absolute rotation rate decreasing over the experimental recordings but changing little in simulations (Fig.~\ref{fig:free}A). Their angular distributions, $p_\alpha$, showed that forward movement did not require the cargo to point along its direction of travel. In field experiments, the rods spent more time in nearly perpendicular orientations, whereas long simulations favored oblique orientations (Fig.~\ref{fig:free}A, insets). These orientations are compatible with ants pulling approximately normal to the rod's sides, allowing collective forces to advance the load without first aligning its long axis with the route.

Longer rods instead developed strongly curved configurations as they moved. In the illustrated 30 cm trial, the rod began nearly straight and progressively bent during transport (Fig.~\ref{fig:free}B). Microscopic simulations initialized from the measured experimental shapes reproduced these contrasting motions. As transport continued, the bent configurations became more persistent. We quantified ongoing deformation using a shape-change rate that removes overall translation and rotation before comparing configurations (Methods). This rate decreased in all four experimental placements, falling by approximately one third on average (Fig.~\ref{fig:free}B), while mean center-of-mass speed increased from approximately 0.7 to $0.9\,\mathrm{cm\,s^{-1}}$ (Fig.~\ref{fig:free}C). Simulations likewise showed reduced shape change alongside increased speed (Fig.~\ref{fig:free}B,C). Nevertheless, mean transport speed increased at every length in both experiment and simulation (Fig.~\ref{fig:free}C). Faster transport therefore accompanied more persistent bent shapes in the long rods, without requiring the cargo to straighten.

Contact with an obstacle changed how collective pulling contributed to transport. When the 5 cm rod encountered an obstacle, a fixed pin, it reoriented and slid past it, escaping after approximately 7 s (Fig.~\ref{fig:escape}A,C,D). As the rod slid past the pin, contact shifted from its midpoint towards an end. Including pin contact and friction in the microscopic model reproduced this sliding escape, although it occurred later, after approximately 18 s. The simulated force traces show how pulling was redistributed as contact moved: the resultant on the arm that shortened fell towards zero, while the other arm remained loaded (Fig.~\ref{fig:escape}A, insets).

The 30 cm rod instead bent around the pin and continued to swing while remaining trapped throughout the 90 s observation window (Fig.~\ref{fig:escape}B,E,F). Its nearest-pin position stayed within the rod interior, so contact provided an effective pivot for continued angular motion. The simulated rod also remained trapped throughout the approximately 85 s episode, with smaller angular excursions than in the experiment. Both simulated arms sustained substantial active forces directed mainly towards the nest at $\theta=0^\circ$ (Fig.~\ref{fig:escape}B, insets). The pin reaction largely balanced their combined forward force, keeping the bent rod loaded against the obstacle while allowing it to swing. Therefore, persistent pulling on both arms coexisted with an interior contact that prevented the rod from sliding free and staying perpetually trapped.

These encounters show how contact geometry changes the outcome of collective pulling. In open space, ants can bend and carry a slender, flexible cargo. At an obstacle, the cargo can become trapped and continue to swing. The simulations show that trapping persisted even while ants on both arms pulled mainly towards the nest. Their combined forward force was largely balanced by the pin, while the rod remained free to bend and swing around the contact. Consensus in pulling direction was therefore insufficient for escape. Freeing the cargo may require the ants to redistribute their efforts between the two arms or temporarily change their pulling direction. This raises a broader question of when a group must reorganize its collective effort, or even break an existing consensus, to escape a bottleneck that otherwise leaves it trapped.

\section*{Discussion}
To our knowledge, this study provides the first account of organismal coordination through a shared load that the group continually reshapes. Within this changing mechanical environment, ants maintain spatially ordered reversals even while different regions of the cargo temporarily move in opposite directions. These observations build on evidence that interaction geometry and response timing shape the spread of behavioral changes~\cite{StrandburgPeshkin2013Visual,Sosna2019Risk,Poel2022Subcritical,Amichay2024Temporal,Hang2026FishModels,Papadopoulou2026Escape}, and that local interactions can support correlations across a group~\cite{Cavagna2010ScaleFree}.

The mean-field theory links these ordered reversals to the interplay between local pulling responses and elastic relaxation. Pulling states retain a bias associated with recent motion while the cargo continues to deform, allowing collective oscillations to emerge even with fixed carrier populations. By accounting for both behavioral and mechanical timescales, the theory predicts approximate reversal delays across lengths and constraints using shared model parameters. Similar feedback between local activity and mechanics organizes collective dynamics in epithelia~\cite{SerraPicamal2012Mechanical,PerezVerdugo2024Excitable,DeLeon2023MechanicalSensing,Brandstatter2023Curvature,Muthukrishnan2026Mechanochemical}, cellular assemblies and living active solids~\cite{Riedl2023Synchronization,Xu2023LivingActiveSolids}, embryonic crystals~\cite{Tan2022LivingChiralCrystals,Chao2026WorkGeneratingCycles} and dense human crowds~\cite{Gu2025CrowdOscillations}.

During free transport, long rods advance in bent configurations that become more persistent as ant group size increases. Microscopic simulations show, however, that increasing group size can reduce transport directionality on compliant loads, accompanied by more compact shapes, stronger rotation and a less persistent resultant pulling direction. The spatial organization of forces and deformation therefore matters alongside group size, connecting these results to elastic actuation and tension-controlled transitions in active solids~\cite{Baconnier2022CollectiveActuation,Baconnier2023TensionTransition}.

Obstacle encounters show how environmental constraints can further reorganize collective motion. Ants negotiate obstructions through exploration and changes in movement strategy~\cite{McCreery2016ObstacleStrategy,Ron2018Bistability}; for a deformable load, contact can also change the mechanical coupling within the group. An interior contact creates a temporary pivot, connecting free transport to the mounted-rod dynamics. In our observations, the short rod slid free as contact shifted towards an endpoint, whereas the long rod remained retained and continued to oscillate. In the simulation, both arms continued pulling mainly towards the nest, while the pin reaction largely balanced their combined forward force. A shared pulling direction was therefore insufficient to release the cargo.

A related problem arises when migrating cells form competing protrusions around junctions or obstacles. Oscillations between cellular arms can delay passage until one protrusion retracts and another becomes dominant~\cite{Ron2024Seesaw,Liu2026BranchedChemotaxis}. In the ant-cargo system, the connected arms are formed by a shared elastic load, and their resultant forces remain directed mainly towards the same destination. These similarities across systems suggest a general principle whereby persistent activity in mechanically coupled parts can keep a system trapped at a bottleneck, making the redistribution of activity and changes in contact geometry central to understanding escape.

Our findings also connect organismal transport to human haptic cooperation, where interaction forces support inference and joint decisions, and coupling stiffness influences the information available to individuals and the spatial extent of the coordinated group~\cite{Takagi2017GoalInference,Pezzulo2021HapticDecisions,PenaPerez2023Stiffness}. They also suggest designing individual response rules and cargo mechanics together in robotic collectives, building on systems that use mechanical coupling, adjustable compliance, and elastic deformation for locomotion and transport~\cite{Li2019ParticleRobotics,Saintyves2024Granulobot,Arbel2025MechanicalTransport,Xi2024Buckling}. Tuning local response times relative to material relaxation offers one possible route to explore, as the timing of individual actions and the mechanics coupling them have been shown to jointly shape the effectiveness of collective transport~\cite{chatterjee2026embodied}. The broader question is, therefore, how behavioral and mechanical timescales interact with environmental constraints to select collective states, and what enables groups to reorganize and transition between them.

\section*{Methods}
\subsection*{Field experiments}
Experiments were conducted with \textit{P. longicornis} ants from two nests at the Weizmann Institute of Science, Israel, during the summers of 2021 and 2022. Silicone rubber rods of lengths $L=5$, 10, 20 and 30 cm were coated with cat food to stimulate cooperative transport. Two square cross-sections provided bending rigidities of $EI=5$ and $6.5\,\mathrm{mN\,cm^2}$, estimated from their geometry and the material's Young's modulus. Rods were placed on a flat arena near the nest and filmed from above at 25 frames per second. Hinged attachments fixed one endpoint while permitting rotation, while clamped attachments additionally restricted its orientation. Mounted-rod recordings followed an initial 10-20 min recruitment period. Further experimental details and group-size estimates are provided in the Supplementary Information.

\subsection*{Image and motion analysis}
The rod centerline was extracted using color segmentation, skeletonization, and spline reconstruction, with consistent endpoint ordering and calibrated spatial coordinates. Chord angles measured from the attachment point described overall angular motion, whereas local tangent angles described motion along the rod. Curvature fluctuations were obtained by subtracting the temporal mean curvature at each position. Experimental and simulated configurations were evaluated using corresponding spatial observables. For freely moving rods, mean center-of-mass speed was calculated as path length divided by elapsed time, and transport directionality, $Q_{\mathrm{trans}}$, as net displacement divided by path length. Shape-change rate was the spatial root-mean-square difference between configurations 2.4 s apart, after centering, contour-length normalization, and optimal rotational alignment, divided by 2.4 s. This removes overall translation and rotation while retaining changes in shape. Early and late measurements were taken from the first and second equal-duration halves of each placement. Tracking procedures and additional motion observables are described in the Supplementary Information.

\subsection*{Microscopic model}
We developed a microscopic model to test whether local force-dependent responses by individual ants, coupled through an elastic cargo, can explain the observed rotations, bending oscillations and transport dynamics~\cite{Gelblum2015AntAmplification}. By tracking individual carrying states and pulling directions, the model connects collective motion to the spatial distribution and changing balance of ant forces.

The cargo was represented as a planar elastic rod with vertices $\mathbf r_j$ connected by segments of rest length $l_0$. Stretching and bending contributed to the elastic energy,
\begin{equation}
    U
    =
    \frac{EA}{2l_0}\sum_i(\ell_i-l_0)^2
    +
    \frac{EI}{2l_0}\sum_j c_j^2
    +
    U_{\mathrm{base}}
    \qquad\text{where}\qquad
    c_j=2\tan\left(\frac{\Delta\theta_j}{2}\right)
    \label{eq:micro_elastic_energy}
\end{equation}
Here, $\ell_i=|\mathbf r_{i+1}-\mathbf r_i|$, $EA$ is the axial stiffness, $EI$ is the bending rigidity, and $\Delta\theta_j$ is the signed turning angle between adjacent segments. The dimensionless quantity $c_j$ measures the discrete turn; for small turns and strains, $c_j/l_0$ approximates local curvature. The boundary contribution $U_{\mathrm{base}}$ imposed the prescribed base director for clamped rods. Hinged rods had a fixed base position but could rotate freely, whereas freely transported rods had no mounted endpoint.

At each unconstrained vertex, overdamped motion balanced elastic forces, ant forces and drag,
\begin{equation}
    \gamma_j\dot{\mathbf r}_j
    =
    -\frac{\partial U}{\partial\mathbf r_j}
    +
    \mathbf F_j^{\mathrm{ant}}
    +
    \mathbf F_j^{\mathrm{contact}}
    \label{eq:micro_force_balance}
\end{equation}
Here, $\gamma_j$ is the vertex drag coefficient. The contact contribution was included only for obstacle simulations and accounted for interaction with the pin and friction. Discretization and boundary implementations are detailed in the Supplementary Information.

Attachment sites were distributed along both sides of the rod. Each site could be empty or occupied by an informed ant, an uninformed puller, or a lifter. For an ant at site $a$, we denote its pulling direction as $\mathbf d_a=\mathsf R(\phi_a)\mathbf n_a$, where $\mathbf n_a$ is the outward normal on its side of the rod and $\mathsf R(\phi_a)$ rotates this normal through angle $\phi_a$. Its active force was
\begin{equation}
    \mathbf f_a
    =
    \begin{cases}
        f_0\mathbf d_a
        & \text{informed ant or uninformed puller}\\
        \mathbf 0
        & \text{lifter or empty site}
    \end{cases}
    \qquad\text{with}\qquad
    \mathbf F_j^{\mathrm{ant}}
    =
    \sum_a W_{ja}\mathbf f_a
    \label{eq:micro_ant_force}
\end{equation}
Here, $f_0$ is the single-ant force scale. A site lying a fraction $\lambda_a$ along segment $i$ assigned weights $W_{ia}=1-\lambda_a$ and $W_{i+1,a}=\lambda_a$ to its endpoints, with all other weights zero. Lifters exerted no in-plane active force.

Newly attached ants were informed and preferentially pulled towards the nest. After losing this directional information, ants responded to the local mechanical force. We expressed this response through the dimensionless cue
\begin{equation}
    z_a
    =
    \frac{\mathbf d_a\cdot\mathbf F_a^{\mathrm{loc}}}
         {F_{\mathrm{ind}}}
    \qquad\text{and}\qquad
    P_{\mathrm{pull}}(z_a)
    =
    \frac{1}{1+\exp(-z_a)}
    \label{eq:micro_force_response}
\end{equation}
Here, $\mathbf F_a^{\mathrm{loc}}$ is the local force interpolated from the rod, and $F_{\mathrm{ind}}$ sets the force scale of the behavioral response. A force aligned with the ant's prospective pulling direction favors pulling, whereas an opposing force favors lifting. For a selected uninformed ant, the probabilities of accepting a change in carrying state were
\begin{equation}
    P_{L\rightarrow P}
    =
    P_{\mathrm{pull}}(z_a)
    \qquad\text{and}\qquad
    P_{P\rightarrow L}
    =
    1-P_{\mathrm{pull}}(z_a)
    \label{eq:micro_conversion_probabilities}
\end{equation}
The same force-dependent bias determined the carrying state adopted after an informed ant lost its directional information. These probabilities describe behavioral responses within the stochastic event procedure; the event scheduling and selection rules are given in the Supplementary Information.

Pulling directions also reorient over a finite response time, $\tau_\phi$. Informed ants reorient towards the nest direction, whereas uninformed pullers reorient towards the local force direction. At an orientation update, an ant moved a fraction $1-\exp(-\Delta t_a/\tau_\phi)$ towards its target angle, where $\Delta t_a$ is the time since its preceding orientation update. Pulling remained within an angular range $|\phi_a|\leq\phi_{\max}$ relative to the local outward normal. Attachment, detachment, forgetting, reorientation and changes in carrying state were updated using a Gillespie-type procedure coupled to overdamped rod motion. Thus, ant forces moved and deformed the cargo, while the resulting mechanical feedback altered subsequent pulling activity and direction.

The single-ant force scale $f_0$ was set to approximately $0.1\,\mathrm{mN}$, corresponding to one model force unit. For the mounted-rod comparisons, force scales and conversion, forgetting and reorientation rates were shared across conditions, while attachment and detachment rates were calibrated for each condition. Parameter values and the configurations used for free transport, obstacle encounters and the parameter-space atlas are provided in the Supplementary Information and Supplementary Table S4.

Free-transport simulations started from measured experimental shapes, with six stochastic realizations per placement. Obstacle simulations additionally included pin contact and friction. For the parameter-space atlas, rod length was fixed at $10\,\mathrm{cm}$, and the target mean attached population, $N$, and dimensionless rigidity, $\chi=EI/(f_0L^2)$, were varied independently. Attachment rates controlled the target population, while the remaining behavioral parameters were held fixed within the atlas. Each condition comprised ten independent stochastic realizations.

\subsection*{Mean-field theory}
The microscopic model combines changes in recruitment, carrying states and pulling directions with cargo deformation. To identify the feedback responsible for collective reversals, we asked whether local changes in pulling activity coupled to elastic deformation were sufficient to generate oscillations and propagation delays without fluctuations in recruitment. We therefore constructed a deterministic mean-field description with fixed informed ($G$) and uninformed ($P$) populations~\cite{Gelblum2016Oscillations,Ron2018Bistability}. 

Each rod segment carries fixed uninformed and informed populations respectively. Uninformed ants can switch between pulling and lifting, so their total number remains constant while their contribution to the active force changes. Let $\rho^{P}_{i,\pm}$ and $\rho^{L}_{i,\pm}$ denote the populations of uninformed pullers and lifters on the two sides of segment $i$. We assume equal total uninformed populations on the two sides and define their pulling imbalance as
\begin{equation}
\rho^{P}_{i,\pm}+\rho^{L}_{i,\pm}=\frac{P}{2}
\qquad\text{and}\qquad
p_i=\rho^{P}_{i,+}-\rho^{P}_{i,-}
\label{eq:mf_populations}
\end{equation}
Thus, $P$ includes both sides of a segment, whereas $p_i$ measures the difference in their pulling activity. Uninformed pullers exert force along the local side normal, while informed ants pull towards the nest. The total active force on segment $i$ is therefore
\begin{equation}
\mathbf f_i^{\mathrm{act}}
=
f_0\left(p_i\mathbf n_i+G\mathbf e_{\mathrm{nest}}\right)
\label{eq:mf_active_force}
\end{equation}
where $f_0$ is the single-ant force scale, $\mathbf n_i$ is the segment normal and $\mathbf e_{\mathrm{nest}}$ is the nest direction. Half of this force is applied to each segment endpoint. At each unconstrained vertex $j$, rod motion obeys
\begin{equation}
\gamma\dot{\mathbf r}_j
=
-\frac{\partial U}{\partial\mathbf r_j}
+\mathbf F_j^{\mathrm{act}}
\label{eq:mf_mechanical_balance}
\end{equation}
where $U$ contains the stretching and bending energies, $\gamma$ is the drag coefficient per vertex, and $\mathbf F_j^{\mathrm{act}}$ is the sum of the assigned segment forces. The hinge fixes the base position, while the clamp also fixes its orientation. The local response depends on the normal velocity of the segment midpoint,
\begin{equation}
u_i
=
\frac{\dot{\mathbf r}_i+\dot{\mathbf r}_{i+1}}{2}
\cdot\mathbf n_i,
\qquad
h_i=\frac{u_i}{\widetilde F_{\mathrm{ind}}},
\qquad
\widetilde F_{\mathrm{ind}}=\frac{F_{\mathrm{ind}}}{\gamma}
\label{eq:mf_velocity_cue}
\end{equation}
Here, $\widetilde F_{\mathrm{ind}}$ is a velocity-response scale. We represent motion-dependent switching by lifter-to-puller rates $k_c e^{\pm h_i}$ and puller-to-lifter rates $k_c e^{\mp h_i}$ on the two sides. Positive normal motion therefore favors pulling on the $+$ side and lifting on the $-$ side, with the opposite bias for negative motion. The resulting gain-loss equations are
\begin{equation}
\dot\rho^{P}_{i,\pm}
=
k_c e^{\pm h_i}
\left(\frac{P}{2}-\rho^{P}_{i,\pm}\right)
-
k_c e^{\mp h_i}\rho^{P}_{i,\pm}
\label{eq:mf_switching}
\end{equation}
The first term recruits lifters into the pulling state and the second removes pullers through conversion to lifting. Subtracting the two side equations gives
\begin{equation}
\dot p_i
=
k_cP\sinh h_i
-
2k_cp_i\cosh h_i
\label{eq:mf_imbalance}
\end{equation}
This can be written as a relaxation towards a motion-dependent pulling imbalance,
\begin{equation}
\dot p_i
=
-\frac{p_i-p_{\mathrm{eq}}(h_i)}{\tau_p(h_i)},
\qquad
p_{\mathrm{eq}}(h)=\frac{P}{2}\tanh h,
\qquad
\tau_p(h)=\frac{1}{2k_c\cosh h}
\label{eq:population_response}
\end{equation}
For a held cue, the imbalance approaches $p_{\mathrm{eq}}$ exponentially. During rod motion, however, the cue changes continuously: pulling deforms and moves the rod, and that motion alters subsequent switching. The finite response time allows pulling to retain a bias associated with preceding motion while the rod begins to reverse. With $k_c=0.7\,\mathrm{s^{-1}}$, the longest held-cue response time is $\tau_0=(2k_c)^{-1}\simeq0.71$ s. Delays between different rod regions arise from these local responses coupled through elastic deformation and the imposed boundary conditions. We solved the coupled nonlinear equations and constructed a reduction using four spatial modes for the segment angles, retaining finite rotations and bending. Reversal delays were extracted from the resulting trajectories using the same observation and processing as for experiments and microscopic simulations. 

The switching response also clarifies how collective pulling depends on population size. For weak, slowly varying cues, $p_i\simeq Pu_i/(2\widetilde F_{\mathrm{ind}})$. In the homogeneous free-translation limit, when informed pulling dominates the force balance, $u_i\propto G$. At fixed length, drag, orientation and informed fraction, this gives $p_i\propto PG\propto N^2$. Increasing population therefore strengthens both the motion-generated cue and the number of ants responding to it. The dashed lines in Fig.~\ref{fig:regimes}A,B identify the bending-to-crumpling crossover through the ensemble-mean contour $\sqrt{12}\langle R_g\rangle/L=0.8$. For hinged rods, this contour approximately follows $\chi\simeq2.1\times10^{-5}N^2$. The elastic energies, shared parameters, modal reduction and analytical shape predictions are detailed in the Supplementary Information.

\subsection*{Reversal propagation and force analysis}
Individual reversal fronts were identified using a common analysis for experimental, microscopic, and theoretical trajectories. Centerlines were sampled at 21 material positions, and unwrapped local tangent angles were differentiated using an 11 s Savitzky--Golay filter. Around sustained end-to-end reversals, local angular-velocity zero crossings were fitted against position as $t_{\mathrm{rev}}(s)=a+bs$. Retained proximal-to-distal fronts satisfied common spatial-coverage, fit-quality and temporal-consistency criteria. The delay between $s/L=0.2$ and 0.8 was $\Delta t=0.6Lb$, with corresponding speed $v=0.6L/\Delta t$.

Reversal-aligned averages were calculated separately. Local directions at $s/L=0.2$, 0.5 and 0.8 were measured using centered 1 cm secants, smoothed with a Gaussian of standard deviation 0.4 s and differentiated. Responses were aligned to the proximal reversal, oriented towards positive proximal post-reversal motion, and normalized by the root mean square angular velocity at each position before averaging. These averages included eligible proximal reversals that did not require downstream ordering. Their mean zero-crossing intervals are therefore distinct from delays fitted to individual retained fronts. Repeated events characterize variation within recordings or model trajectories.

Simulated axial loading was calculated as $T=EA(\ell/\ell_0-1)$, where $\ell$ and $\ell_0$ are instantaneous and rest segment lengths. Positive and negative values denote tension and compression. Tensile and compressive components were averaged separately over time and rest-length-weighted segments. Instantaneous active-force alignment was
$P_F=|\sum_i\mathbf f_i|/\sum_i|\mathbf f_i|$, where $\mathbf f_i$ denotes an individual active force; ensemble alignment used the ratio of the corresponding time integrals.

\subsection*{Weak-bending shape of a rotating hinged rod}
To understand how a rod can maintain a bent shape during sustained motion, we derived a weak-bending approximation for the hinged rod. Let $\Theta$ denote its overall orientation relative to the nest direction, and let $y(s,\Theta)$ describe the small transverse displacement from this rotating reference axis. We assume that the shape adjusts rapidly compared with changes in $\Theta$ and neglect corrections from axial prestress. On a persistent positive-rotation branch, strong local motion cues approximately saturate the pulling imbalance over most of the rod, giving $p\simeq P/2$. The transverse active force per unit length is then
\begin{equation}
    q(\Theta)
    =
    \frac{f_0}{\ell_0}
    \left(\frac{P}{2}-G\sin\Theta\right)
    \label{eq:hinged_active_loading}
\end{equation}
where $\ell_0$ is the reference segment length. Rotation at angular speed $\Omega=\dot\Theta$ produces a local transverse velocity $s\Omega$. Writing the drag per unit length as $\zeta=\gamma/\ell_0$, torque balance and the transverse force balance give
\begin{equation}
    \Omega(\Theta)
    =
    \frac{3q(\Theta)}{2\zeta L}
    \qquad\text{and}\qquad
    EI\,\frac{\partial^4 y}{\partial s^4}
    =
    q(\Theta)\left(1-\frac{3s}{2L}\right)
    \label{eq:hinged_shape_balance}
\end{equation}
Thus, even uniform active pulling can maintain bending because rotational drag increases with distance from the hinge. The hinge fixes position but exerts no bending moment, giving $y(0)=y''(0)=0$, while the free end satisfies $y''(L)=y'''(L)=0$. Defining the overall orientation by $\int_0^L s\,y(s,\Theta)\,\mathrm ds=0$ removes the remaining freedom to rotate the reference axis. Integrating Eq.~\eqref{eq:hinged_shape_balance} then gives
\begin{equation}
    y(s,\Theta)
    =
    \frac{q(\Theta)}{EI}
    \left[
        \frac{L^3s}{105}
        -\frac{Ls^3}{24}
        +\frac{s^4}{24}
        -\frac{s^5}{80L}
    \right]
    \label{eq:hinged_weak_bending_shape}
\end{equation}
This solution predicts a spatial bending profile whose amplitude changes with the rod's orientation through $q(\Theta)$. It describes weak deformation during persistent rotation as seen in the 5 cm rods. The detailed derivation, finite-segment correction used for the short-rod prediction, and comparisons with the full mean-field model are provided in the Supplementary Information.

\bibliography{references}

\end{document}